\pdfoutput=1

\documentclass[letterpaper, 10 pt, conference]{ieeeconf}  

\IEEEoverridecommandlockouts                              

\usepackage{amsmath, amssymb, mathtools}
\usepackage{color}
\usepackage{hyperref}
\usepackage{subfig}

\newtheorem{theorem}{Theorem}
\newtheorem{proposition}{Proposition}
\newtheorem{corollary}{Corollary}
\newtheorem{lemma}{Lemma}
\newtheorem{assumption}{Assumption}

\newtheorem{remark}{Remark}
\newtheorem{definition}{Definition}

\newcommand{\zon}{\mathcal{Z}}
\newcommand{\mzon}{\mathcal{M}}
\newcommand{\calX}{\mathcal{X}}
\newcommand{\calS}{\mathcal{S}}
\newcommand{\calU}{\mathcal{U}}
\newcommand{\R}{\mathbb{R}}
\newcommand{\N}{\mathbb{N}}
\newcommand{\Z}{\mathbb{Z}}

\newcommand{\Fnorm}[1]{|\!|\!| #1 |\!|\!|}
\newcommand{\norm}[1]{ \| #1 \|}
\newcommand{\abs}[1]{ \left\lvert #1 \right\rvert }
\newcommand{\diag}[1]{\mathrm{diag}\left(#1\right)}

\title{\LARGE \bf
Robust Data-Driven Tube-based Zonotopic Predictive Control for Unknown Bilinear Systems
}

\author{Mahsa Farjadnia$^{1,\dagger,\star}$, Simona Cozzolino$^{2,\dagger}$, Marco Molinari$^{1}$,\\Karl Henrik Johansson$^{3}$, Francesco Lo Iudice$^{2}$, Angela Fontan$^{3}$
\thanks{This work was supported by the Swedish Energy Authority and IQ Samhällsbyggnad project DOCENT (project number P2023-01513, agreement 2023-205321), by the Digital Futures project HiSSx, and by the Knut and Alice Wallenberg Foundation Wallenberg AI, Autonomous Systems and Software Program (WASP),} %
\thanks{$^{\star}$Corresponding author. E-mail: mahsafa@kth.se.}
\thanks{$^{\dagger}$First two authors have equal contribution.}%
\thanks{$^{1}$M. Farjadnia and M. Molinari are with the Department of Energy Technology, KTH Royal Institute of Technology, Stockholm, Sweden. \{marcomo,mahsafa\}@kth.se.}%
\thanks{$^{2}$S. Cozzolino and F. Lo Iudice are with the Department of Electrical Engineering and Information Technology, University of Naples Federico II, Naples, Italy.
{francesco.loiudice2@unina.it}.}%
\thanks{$^{3}$K. H. Johansson and A. Fontan are with the Department of Decision and Control Systems, KTH Royal Institute of Technology, Stockholm, Sweden
        \{kallej,angfon\}@kth.se.}%
}

\begin{document}

\maketitle
\thispagestyle{empty}
\pagestyle{empty}

\begin{abstract}

This work presents a robust, data-driven, tube-based zonotopic predictive control approach for discrete-time bilinear systems, designed to ensure recursive feasibility under bounded process noise. The proposed approach includes two phases. In the learning phase, we compute an over-approximation of all system models consistent with past input and state data using zonotopic set representations. In addition, a state feedback controller is designed to stabilize the error dynamics of the bilinear system. In the control phase, we formulate an optimization problem guaranteeing recursive feasibility and robust constraint satisfaction. The effectiveness of the proposed approach is demonstrated through a numerical case study involving a building HVAC application.
\end{abstract}

\section{INTRODUCTION}

Bilinear control systems are a class of nonlinear dynamical systems characterized by bilinear functions modeling the relationships between state and control variables. These systems can be found in a wide range of applications, including biology, macroeconomics, and various engineering systems \cite{elliott2009bilinear}. One application of particular interest, given its significant impact on sustainability, energy efficiency, and occupant comfort, lies in building automation. 
Heating, ventilation, and air-conditioning (HVAC) systems are widely used systems in both commercial and residential buildings, where their operation is crucial for maintaining indoor comfort and air quality, and can be seen as examples of bilinear control systems. Indeed, in many residential buildings in Europe \cite{Sturzenegger2016Model}, critical components of HVAC systems are air-handling units (AHUs), which supply conditioned air to the room via a variable-speed fan, effectively introducing bilinearity in the building thermal dynamics \cite{Sturzenegger2016Model,Maddalena2020DataDriven,zhang2023room}.
Recent years have seen a growing body of research on control strategies for HVAC systems aimed at improving the energy efficiency and sustainability of buildings. This interest is motivated by the fact that HVAC systems are among the primary contributors to increased energy demand and emissions in buildings (see e.g., \cite{perez2008review-,FARJADNIAElsevier}, and references therein) and that, overall, the building sector accounts for a significant share of global final energy consumption and global greenhouse gas emissions, with recent estimates indicating values as high as 34\% (21\% from the residential sector only) and 26\% (17\% from the residential sector only), respectively \cite{IEA_Building}. 

The proposed control strategies are often based on model predictive control (MPC), a well-established technique in the field of control systems \cite{afram2014theory}, which uses knowledge of the building's thermal dynamics to optimize HVAC performance while guaranteeing that operational and comfort constraints are satisfied. Depending on the level of complexity, MPC formulations have been developed for linear systems \cite{Parisio2014HVAC,Bünning2022PILR,Lefebure2022Distributed,Smith2023Multicarrier}, bilinear systems \cite{kelman2011bilinear,huang2011model}, and nonlinear system representations \cite{hou2022nonlinear,mork2022nonlinear}. However, obtaining an accurate model of the building dynamics (required for MPC) is often challenging in practice \cite{drgovna2020all}. To mitigate this modeling challenge, data-driven control approaches have received considerable attention (examples include \cite{Khosravi2019DataDriven,bilgic2024data}).
In addition, recent studies have utilized zonotopes (see, e.g., \cite{Kuhn1998,Althoff2010PhD,farhadsefat2011norms} for an overview) to represent unknown but bounded disturbances within a reachability analysis framework. Zonotopes have properties that make them particularly well-suited for an efficient computation of reachable sets, i.e., the set of states that can be reached given a set of uncertain initial states and inputs.
A data-driven reachability analysis is presented in \cite{alanwar2023data} for different types of systems generating the data, including linear time-invariant, nonlinear, and polynomial dynamical systems. Building on this seminal study, data-driven zonotopic control strategies have been proposed for both linear \cite{farjadnia2024robust} and nonlinear systems \cite{alanwar2022robust,Farjadnia2023Robust}. These methods typically involve two phases: (i) an offline or online learning phase, during which a data-driven representation of the system dynamics is derived, and (ii) a control phase, in which properties such as robust constraint satisfaction, recursive feasibility, and closed-loop stability are addressed, depending on the specific formulation.

This work aims to develop and analyze a robust data-driven tube-based zonotopic predictive control method for unknown bilinear systems, subject to bounded process noise as well as state and input constraints. 
Our main contributions are twofold. First, we introduce a learning algorithm to compute a data-driven zonotopic representation of the bilinear system. Second, under the assumption of a scalar system state, we develop a robust tube-based data-driven predictive control strategy that guarantees recursive feasibility and robust constraint satisfaction.
Building on prior works \cite{farjadnia2024robust,alanwar2022robust,Farjadnia2023Robust}, the proposed approach extends the analysis to bilinear systems without relying on linearization. Compared to the linear setting considered in \cite{farjadnia2024robust}, the bilinear terms give rise to new technical challenges, even in the scalar-state case addressed in this work.  Specifically, these terms introduce a dependency of the closed-loop error dynamics under a robustifying feedback law on the predictive controller, which makes proving the existence of a robust positively invariant set for the error dynamics challenging. The dependence further complicates the recursive feasibility analysis of the optimal control problem. While future work will aim to extend these theoretical results to $n_x$-dimensional systems ($n_x>1$), the current focus on scalar systems does not pose a limitation in the application of interest, i.e., HVAC control in smart buildings, where a primary objective is single-zone temperature regulation.

The remainder of the paper is structured as follows. Section~\ref{sec:preliminaries} outlines necessary notation and technical background. Section~\ref{sec:problem-formulation} details the problem setup. Section~\ref{sec:DPC} introduces the proposed approach. Section~\ref{sec:numerical-simulations} demonstrates the results through a numerical case study. Finally, Section~\ref{sec:conclusion} provides concluding remarks.

\section{Mathematical Preliminaries}\label{sec:preliminaries}

\subsection{Notations}

The sets of natural numbers, nonnegative integers, $n$-dimensional real vector space, and the space of real $n \times m$ matrices are denoted by $\N$, $\Z_{\geq 0}$, $\R^{n}$, and $\R^{n \times m}$. A positive (resp. negative) definite matrix $A$ is denoted by $A>0$ (resp. $A<0$). For any $A\in \R^{n \times m}$, the Frobenius norm is defined by $\norm{A}_F= \sqrt{\mathrm{trace}(A^\top A )}$. The notation $(A)_j$ refers to the $j$-th column of $A$, $A^{\top}$ denotes its transpose, and $A^\dagger$ is its Moore-Penrose pseudoinverse. $\diag \cdot$ denotes the diagonal operator, which constructs a diagonal matrix from its arguments. For a vector $x$, $\abs{x}$ is its element-wise absolute value.  $0_n$ denotes the $n$-dimensional zero vector. When no confusion arises, we use $0$ to denote a matrix of appropriate dimension.

\subsection{Set representation}

This section summarizes the definitions of zonotopes and matrix zonotopes used in this work \cite{Kuhn1998,Althoff2010PhD,farhadsefat2011norms}.

\begin{definition}[Zonotope]
    Given a center vector $c_{\zon} \in \R^n $ and generator vectors $g_{\zon_i}\in\R^n$ for $i = 1,\ldots,\gamma_{\zon}$, a zonotope is defined as $\zon = \Big\{ x \in \R^{n} \Big| x = c_{\zon} + \sum_{i=1}^{\gamma_\zon} \beta_i\, g_{\zon_i},-1 \leq \beta_i\leq 1 \Big\}$. The compact notation $ \zon = \langle c_{\zon},G_{\zon} \rangle$ is used throughout the paper, where $G_{\zon} = [g_{\zon_1}\dots g_{\zon_{\gamma_\zon}}]\in \R^{n\times \gamma_\zon }$ \cite{Kuhn1998}. 
\end{definition}

A zonotope $\zon$ can be over-approximated by an interval set \cite[Prop.~2.2]{Althoff2010PhD} as $I = \mathrm{int}(\zon) = [c_{\zon} - \Delta g, c_{\zon} + \Delta g], \quad \Delta g = \sum_{i=1}^{\gamma_\zon} |g_{\zon_i}|$.
An interval $I = [\underline{I}, \overline{I}]$ can, in turn, be represented as a zonotope by $\zon = \mathrm{zonotope}(\underline{I}, \overline{I})$.

For a given matrix $L \in \R^{m \times n}$, the linear mapping of a zonotope $\zon$ is a zonotope defined by $L\zon = \langle Lc_{\zon}, LG_{\zon} \rangle$.
Let $\zon_1 = \langle c_{\zon_1}, G_{\zon_1} \rangle \subset \R^n$ and $\zon_2 = \langle c_{\zon_2}, G_{\zon_2} \rangle \subset \R^n$. The Minkowski sum, Minkowski difference, and Cartesian product of these zonotopes are computed as:
\allowdisplaybreaks
\begin{align*}
\zon_1 \oplus \zon_2  
    &= \Big\langle c_{\zon_1 }+ c_{\zon_2 },[G_{\zon_1 } \, \, G_{\zon_2 }] \Big\rangle,
    \\
    \zon_1\ominus \zon_2  
    &= \{ z_1 \in \R^n\,|\, z_1 \oplus \zon_2 \subseteq \zon_1\},
\\
    \mathcal{Z}_1 \times \zon_2 
    &= \left\langle \begin{bmatrix} c_{\zon_1}\\ 
    c_{\mathcal{Z}_2} \end{bmatrix},
    \begin{bmatrix} G_{\zon_1} & 0 \\ 0 & G_{\zon_2} \end{bmatrix}
   \right\rangle.
\end{align*}

A matrix zonotope is denoted by $\mzon = \langle C_{\mzon}, G_{\mzon} \rangle$ and it is defined by a center matrix $C_{\mzon} \in \R^{n \times m}$ and $\gamma_{\mzon} \in \N$ generator matrices collected as $G_{\mzon} = [G_{\mzon_1}  \cdots G_{\mzon_{\gamma_\mzon}}] \in \R^{n \times (m\gamma_{\mzon})}$ \cite[p.~52]{Althoff2010PhD}. A matrix zonotope can be over-approximated by an interval matrix $I_{\mzon} = \mathrm{int}(\mzon) = [\underline{\mzon}, \overline{\mzon}]$, where $\underline{\mzon}, \overline{\mzon} \in \R^{n \times m}$ denote the lower and upper bounds, respectively. The Frobenius norm of the interval matrix $I_{\mzon}$ is given by
$\Fnorm{I_\mzon}_F = \norm{|I_{\mzon_c}|+\Delta}_F$,
where $I_{\mzon_c} = 0.5(\overline{\mzon}+\underline{\mzon})$,  $\Delta = 0.5(\overline{\mzon}-\underline{\mzon})$, and $|I_{\mzon_c}|$ denotes element-wise absolute value of the matrix $I_{\mzon_c}$ \cite{farhadsefat2011norms}.

\subsection{Set Invariance and Domain of Attraction}
This section reviews the concept of set invariance for dynamical systems subject to bounded uncertainties \cite{mayne2005robust} and an estimation of the domain of attraction (DA) in the absence of uncertainties \cite[Section~4.1]{khalil}.

Consider a discrete-time system with state constraints defined by the set $\calX$
and a process noise bounded by a zonotope $\zon_w$: 
\begin{align}
    x&(k+1) =f(x(k),w(k)), \notag \\
    &x(k)\in \calX \subset \R^{n_x},  \; w(k)\in \zon_w\subset \R^{n_w},\forall\, k\in \Z_{\geq 0}.
    \label{eq:sys-preliminaries}
\end{align}
\begin{definition}[Robustly positive invariant set]
A set $\mathcal{S} \subset \R^{n_x}$ is said to be robustly positive invariant for the system \eqref{eq:sys-preliminaries} if $\forall\, x(k) \in \mathcal{S}, \forall\, w(k) \in \zon_w$, the successor state satisfies  $x(k+1) \in \mathcal{S}$, $\forall\, k\in \mathbb{Z}_{\geq 0}$.
\end{definition}

\begin{definition}[Estimate of a domain of attraction]
    Consider system~\eqref{eq:sys-preliminaries} with $w(k)=0$, $\forall\, k\in \mathbb{Z}_{\geq 0}$ defined on a domain $D \subset \R^{n_x}$. Let $x=0$ be an equilibrium point of the system. A set $\calS \subset D$ is said to be an estimate of the domain of attraction of the equilibrium point $x = 0$, if $\calS$ is positively invariant with respect to the system, and if there exists a Lyapunov function $V(x)$ satisfying the conditions for asymptotic stability of the equilibrium on $\calS$, namely: $V(0)=0$, $V(x(k))>0  \quad \forall x(k) \in \calS \setminus \{0\}$ and $\Delta V = V(x(k+1))-V(x(k))< 0 \quad \forall x(k) \in \calS \setminus \{0\}$.
\end{definition}

\section{Problem Formulation}\label{sec:problem-formulation}
We consider the discrete-time bilinear control system
\begin{equation}
    \begin{aligned} \label{eq:bil_sys}
    x(k+1)=Ax(k)+Bu(k)+N(x(k) \otimes u(k))+w(k),
    \end{aligned}
\end{equation}
where $A \in\R^{n_x \times n_x}$, $B \in\R^{n_x \times n_u}$, and $N=[N_1\ N_2 \cdots N_{n_x}] \in\R^{n_x \times n_un_x}$ are unknown system matrices, $x(k) \in \zon_x = \langle c_{z_x},G_{z_x}\rangle \subset \R^{n_x}$ 
and $u(k) \in \zon_u = \langle c_{z_u},G_{z_u}\rangle \subset \R^{n_u}$ denote the state and the control input of the system at time $k \in \Z_{\geq 0}$ respectively, and $w(k)$ denotes the process noise. Input and state constraints are
\begin{equation}
    \begin{aligned} \label{eq:constraints}
        u(k) \in \calU \subseteq \zon_u, \quad x(k) \in \calX \subseteq \zon_x.
    \end{aligned}
\end{equation}
In \eqref{eq:constraints}, $\zon_u$ and $\zon_x$ specify admissible domains for the control input and state, respectively, reflecting inherent problem constraints and potential physical limitations.

We begin by outlining a standing assumption that holds throughout the paper.

\begin{assumption} \label{assmp:noise}
    The process noise $w(k)$ is bounded by a known zonotope, i.e., $w(k) \in \zon_w = \langle c_{z_w},G_{z_w}\rangle \ \forall k \in \Z_{\geq 0} $, and contains the origin.
\end{assumption}

We aim to address a receding horizon optimal control problem that guarantees recursive feasibility, by relying solely on the available input and noisy state data of the bilinear system \eqref{eq:bil_sys} and without requiring explicit knowledge of the underlying system matrices. Specifically, we assume access to $n_T$  past input-state trajectories of different lengths, denoted by $T_i+1$, for $i = 1, \dots, n_T$. Each trajectory is represented as $\{u(k)\}^0_{k=-T_i}$ and $\{x(k)\}^0_{k=-T_i}$, where negative indices correspond to data obtained from offline experiments. For simplicity, we consider a single sufficiently long trajectory ($n_T = 1$) and collect all the input and noisy state data into the following matrices
\begin{align*}
    X_+ &= [x(-T+1) \quad x(-T+2) \  \cdots \ x(0)], \\
    X_- &= [x(-T) \quad x(-T+1) \  \cdots \ x(-1)], \\
    U_- &= [u(-T) \quad u(-T+1) \  \cdots \ u(-1)].
\end{align*}
We then define the \emph{state-input Kronecker matrix} as $XU_- =
    \begin{bmatrix}
        x(-T) \otimes u(-T) & \cdots & x(-1) \otimes u(-1)
    \end{bmatrix}$. Finally, we define
\begin{equation}\label{eq:D_mats}
D_- =
\begin{bmatrix}
X_- \\[1mm]
U_- \\[1mm]
XU_-
\end{bmatrix}, \qquad
D =
\begin{bmatrix}
X_+ \\[1mm]
X_- \\[1mm]
U_- \\[1mm]
XU_-
\end{bmatrix},
\end{equation}
collecting all available past data. We make the following standing assumption, which is essential for the data-driven approach introduced in the next section.
\begin{assumption}
    We assume that the data matrix $D_-$ has full row rank, i.e., rank($D_-$)\ =\ $n_x+n_u+n_x\times n_u$.
\end{assumption}

From Assumption \ref{assmp:noise}, it follows that the sequence of unknown noise corresponding to the available input-state trajectory $W_- = [w(-T) \quad w(-T+1) \  \cdots \ w(-1)]$ belongs to a matrix zonotope denoted by $\mzon_w=\langle C_{\mzon_w},G_{\mzon_w}\rangle$
with $C_{\mzon_w}\in \R^{n_x \times T}$ and $G_{\mzon_w}\in \R^{n_x \times T\gamma_{\mzon_w}}$. The matrix zonotope $\mzon_w$ is obtained by concatenating several noise zonotopes $\zon_w$ \cite{alanwar2023data}.

\section{Robust Data-Driven Predictive Control}\label{sec:DPC}
Here, we propose a zonotopic predictive control approach for the unknown bilinear system~\eqref{eq:bil_sys} subject to process noise. The approach consists of an offline learning phase (Section~\ref{subsec:Learning}) and an online control phase (Section~\ref{subsec:Control}).
\subsection{Learning Phase}\label{subsec:Learning}
The purpose of the learning stage is to replace the conventional model-based representation used in MPC with a data-driven system description. This representation is expressed as a matrix zonotope that over-approximates the set of all system models consistent with the collected input and noisy-state measurements (see Lemma~\ref{lem:setofABN}). Building upon this, ideas from tube-based robust MPC are employed to construct a nominal model and a feedback control law to ensure that the resulting closed-loop error dynamic is asymptotically stable. 

Building on insights from \cite{alanwar2023data}, the following lemma characterizes the set of system matrices consistent with the collected data through a matrix zonotope.
\begin{lemma} \label{lem:setofABN}
     Given the data matrices $D_-$ and $D$ in \eqref{eq:D_mats}, the matrix zonotope
    \begin{align} \label{eq:M_D}
        \mzon_D = (X_{+} \oplus - \mzon_w)D^{\dagger}_-,
    \end{align}
     contains every triplet $[A \ B \ N]$ that is consistent with the data $D$ and the noise zonotope $\mzon_w$. 
\end{lemma}

\begin{proof}
    We know that for any  $[ A\  B\  N]$, there exists $W_-\in\mzon_w$ such that
    \begin{equation} \label{eq:data-equation}
         AX_-+ BU_-+N XU_-=X_+-W_-.
    \end{equation}
    Every $W_-\in\mzon_w$ can be represented through a particular selection of coefficients $\hat{\beta}_{\mzon_{w_i}}$, $-1\leq \hat{\beta}_{\mzon_{w_i}} \leq 1, i=1,\dots, \gamma_{\mzon_w} $, yielding a matrix that belongs to the matrix zonotope $\mzon_w$, i.e., $W_- = C_{\mzon_w}+ \sum_{i=1}^{\gamma_{\mzon_w}}\hat{\beta}_{\mzon_{w_i}}G_{\mzon_{w_i}}\in \mzon_w$.
    Right-multiplying both sides of \eqref{eq:data-equation} by $\begin{bmatrix}
        X_-\\ U_- \\ XU_- \end{bmatrix}^\dagger$ yields 
    \begin{equation} \label{eq:data-equation_2}
        [ A\  B\ N] = \left(X_{+}-C_{\mzon_w}- \sum_{i=1}^{\gamma_{\mzon_w}}\hat{\beta}_{\mzon_{w_i}} G_{\mathcal{M}_{w_i}}\right)\begin{bmatrix}
        X_{-}\\
        U_{-} \\
        XU_{-}
    \end{bmatrix}^\dagger.
    \end{equation}
     Consequently, for every $[A\ B\ N]$, there exists $\hat{\beta}_{\mathcal{M}_{w_i}}$, $-1\leq \hat{\beta}_{\mathcal{M}_{w_i}} \leq 1, i=1,\dots, \gamma_{\mathcal{M}_w} $, such that \eqref{eq:data-equation_2} holds. Therefore, for all $[ A\  B\ N]$ consistent with data \eqref{eq:D_mats}, it follows that $[ A\  B\  N]\in\mzon_D$ as defined in \eqref{eq:M_D}.
\end{proof}

Similar to standard tube-based MPC, we introduce a nominal system corresponding to model \eqref{eq:bil_sys} 
\begin{align} \label{eq:nominalsys}
    \bar{x}(k+1)=\bar{A}\bar{x}(k)+\bar{B}\bar{u}(k)+\bar{N}(\bar{x}(k) \otimes\bar{u}(k)), 
\end{align}
where $\bar{x}(k)$ and $\bar u(k)$  are the nominal state and nominal control input, and the nominal system matrix $\bar{M}=[\bar{A} \quad\bar{B}\quad\bar{N}]$ is selected from the matrix zonotope $\mathcal{M}_D$.

Based on the nominal model, the control input to the true system \eqref{eq:bil_sys} is given by
\begin{equation}\label{eq:feedback-policy}
    u(k) = \bar u(k) + K (x(k)-\bar x(k)).
\end{equation}
In \eqref{eq:feedback-policy}, the term $K(x(k)-\bar x(k))$ ensures that the state $x(k)$ remains sufficiently close to the nominal state $\bar x(k)$, thereby compensating for the mismatch between the true model \eqref{eq:bil_sys} and the nominal model \eqref{eq:nominalsys}.
We can rewrite the system dynamics as follows
\begin{align*}
    x(k+1)=(\bar{M}+\Delta M)\begin{bmatrix} x(k)\\ u(k)\\ x(k) \otimes u(k) \end{bmatrix} + w(k),
\end{align*}
where $\Delta M = M - \bar{M}$.
Following the methodology in \cite{farjadnia2024robust}, the lemma below over-approximates the effect of the model mismatch by a zonotope.

\begin{lemma} \label{lem:mismatch}
    Given the available state-input data $D$, for any trajectory $(x,u)$ generated by \eqref{eq:bil_sys} such that $(x,u) \in \zon_x \times \zon_u$, the effect of the model mismatch $\Delta M$ is over-approximated by 
    \begin{align} \label{eq:model-mismatch-bound}
        \Delta M\begin{bmatrix}
        x(k)\\
        u(k)\\
        x(k) \otimes u(k)
        \end{bmatrix} \in \zon_M \oplus \zon_\epsilon, 
    \end{align}
    where the zonotopes $\zon_M$ and $\zon_\epsilon$ are computed as 
    \begin{align} \label{eq:z_m}
        \zon_M = \mathrm{zonotope}(\underline{z}_m, \overline{z}_m) \oplus - \mathcal{Z}_w,
    \end{align}
    with $\underline{z}_m = \min_{j=1,...,T}((X_+)_j-\bar{M}(D_-)_j)$, $\overline{z}_m=\max_{j=1,...,T}((X_+)_j-\bar{M}(D_-)_j)$, and
    \begin{align}
        \zon_\epsilon = \langle 0_{n_x}, \mathrm{diag}( \Fnorm{I_{\mzon_D}}_F
      \ \delta,\dots,\Fnorm{I_{\mzon_D}}_F \delta)\rangle,
    \end{align}
where $I_{\mathcal{M}_D}=\mathrm{int}(\mathcal{M}_D)$ and $\delta$ is the covering radius of $D_-$.
\end{lemma}

\begin{proof}
First, observe that for any column $(D_{-})_j$ together with its corresponding noise realization $(W_-)_j \in \zon_w$, then the data equality $(X_+)_j - (W_-)_j = (\bar{M} + \Delta M)(D_-)_j$ holds.
This directly implies
\begin{equation} \label{eq:mismatch_bilinear}
    \Delta M (D_-)_j \in (X_+)_j - \bar{M}(D_-)_j \oplus -\zon_w, 
    \; \forall j = 1, \dots, T.
\end{equation}
An over-approximation of the right-hand side of \eqref{eq:mismatch_bilinear} over all $(D_-)_j$ and associated noise realizations, yields the zonotope $\zon_M$  defined in \eqref{eq:z_m}.
To complete the proof, we over-approximate the model mismatch for all $(x, u, x \otimes u) \in \zon_x \times \zon_u \times \zon_{xu}$, where $\zon_{xu}$ denotes an interval over-approximation\footnote{Note that computing monomials (or Kronecker-type combinations) of domains represented by zonotopes is generally not possible due to the nonlinearity of these operations \cite{alanwar2023data}. To address this, we approximate the state and input domains by interval sets, for which the corresponding monomials can be efficiently computed using interval arithmetic.} of the set $\{\, x \otimes u \mid x \in \zon_x,\; u \in \zon_u \,\}$. Since $\zon_x \times \zon_u\times \zon_{xu}$ is compact and the data set is nonempty, all data points $(D_-)_j, j = 1, \dots, T,$ are relatively dense in this domain. Therefore, there exists a scalar $\delta \geq 0$, referred to as the covering radius of $D_-$, such that, for any
$ z(k) =  \begin{bmatrix} x(k)^\top & u(k)^\top & (x(k) \otimes u(k))^\top
\end{bmatrix}^\top \in \zon_x \times \zon_u \times \zon_{xu},$
there exists a $(D_-)_j$ satisfying $\| z(k) - (D_-)_j \| \leq \delta$. Then, for any $z(k)$ and $(D_{-})_j$, we have $\| \Delta M (z(k) - (D_-)_j) \|
\leq \| \Delta M \| \, \| z(k) - (D_-)_j \|
\leq 2\Fnorm{I_{\mzon_D}}_F \delta$.
which implies \eqref{eq:model-mismatch-bound} and concludes the proof. 
\end{proof}

\begin{remark}
    [Computing $\delta$] An estimate of the covering radius $\delta$, as defined in \cite{montenbruck2016some}, is obtained by applying the method described in \cite{alanwar2023data}, based on the collected data $D$.
\end{remark}

We now define the error as $e(k)=x(k)-\bar{x}(k)$ representing the difference between the measured state and the nominal state. Accordingly, the dynamics of the controlled error can be expressed as $e(k+1) = Ax(k) + Bu(k) + N(x(k) \otimes u(k)) + w(k) - \bar{A}\bar{x}(k) - \bar{B}\bar{u}(k) - \bar{N}(\bar{x}(k) \otimes \bar{u}(k))$. Let $ \Delta A = A - \bar{A}$, $\Delta B = B - \bar{B}$, and $\Delta N = N -\bar{N}$. Substituting the feedback policy \eqref{eq:feedback-policy} into the equation above yields
\begin{align*} %
e(k+1) =& \bar{A} e(k) + \bar{B} K e(k) 
   + \bar{N} \big(e(k) \otimes \bar{u}(k)\big)\\ 
   &+ \bar{N} \big(x(k) \otimes K e(k)\big)
   + \phi(k), 
\end{align*}
with
\begin{align*} 
    \phi(k) = [\Delta A \quad \Delta B \quad \Delta N \quad I] 
     \begin{bmatrix}
     x(k) \\
     u(k) \\
     x(k) \otimes u(k) \\
     w(k)
     \end{bmatrix}. 
\end{align*}
Note that, according to Lemma~\ref{lem:mismatch}, we have $\phi(k)\in \zon_\phi = \zon_M \oplus \zon_\epsilon \oplus \zon_w$. Without loss of generality, we assume that the set $\zon_M$ includes the origin. Consequently, the set $\zon_\phi$ also contains the origin.

To ensure robustness of our approach, it is necessary to guarantee the existence of a robustly positive invariant (RPI)  set, denoted by $\calS_\phi$,  for the error dynamics. This, in turn, ensures that the true trajectory $x$ remains within the tube obtained by centering $\calS_\phi$ around the nominal trajectory $\bar{x}$. In what follows, we propose a method to compute a local feedback controller $K$ that stabilizes the error dynamics and determines the corresponding RPI set.

\begin{remark}
    Note that the proposed approach is developed for the scalar case, where $x(k)\in \R$, and consequently $e(k)\in \R$. This restriction is motivated by the challenges associated with handling bilinear systems, namely that the predictive control input $\bar{u}(k)$ in \eqref{eq:feedback-policy} affects the stability of the error dynamics $e(k)$. Moreover, the scalar formulation adequately captures the characteristics of the considered building application (see Section~\ref{sec:numerical-simulations}). The extension of the proposed method to the general multidimensional case will be addressed in future work.
\end{remark}

The error dynamics in the scalar case can be expressed as
\begin{subequations}
\begin{align} \label{eq:error-dynamics-scalar} 
    &e(k+1)=\bar{L}_K(x(k),\bar u(k) ) e(k) + \phi(k),\\
    \label{eq:L_K_def}
    &\bar L_K(x(k),\bar u(k) ) = \bar{a}+\bar{b}K+\bar{n}\bar{u}(k)+x(k)\bar{n}K,
\end{align}
\end{subequations}
where $\bar{a},\bar{b},\bar{n}$ are nominal system constants. 

To guarantee the existence of an RPI set $\mathcal{S}_\phi$ for the error dynamics~\eqref{eq:error-dynamics-scalar}, we first prove that there exists a nonempty estimate of domain of attraction $\calS$ of the equilibrium $e(k)=0$ when $\phi(k)= 0$. Establishing this result then allows us to prove the existence of the RPI set $\mathcal{S}_\phi$ for the case $\phi(k)\neq 0$. To this end, we first present two preliminary propositions.

\begin{proposition} \label{prop:nonempty_minkowski_sum}
Let $\calX = [x_1, x_2] \subset \R$ and $\calS= [-s, s]\subset \R$ with $x_1 < x_2$ and $s>0$. Then, the Minkowski difference of these scalar intervals is given by 
\begin{equation} \label{eq:XminusS}
    \calX \ominus \calS = [x_1 + s,\, x_2 - s],
\end{equation}
and it is nonempty if and only if
\begin{equation} \label{eq:s_condition}
    0 < s \leq (x_2 - x_1)/2.
\end{equation}
\end{proposition}

\begin{proof}
By definition of the Minkowski difference, $\calX \ominus \calS
    = \left\{\, x \in \R \;\middle|\; 
    x + e \in \calX, \; \forall e \in \calS \,\right\}$.
According to this definition, $x - s \geq x_1$, and $x + s \leq x_2$,
which can be rewritten as $x \in [x_1 + s,\, x_2 - s]$. Consequently, the Minkowski difference is given by the interval~\eqref{eq:XminusS}. This interval is nonempty if and only if its lower bound is strictly smaller than its upper bound. Hence, \eqref{eq:s_condition} $\iff \mathcal{X} \ominus \mathcal{S} \neq \emptyset$.

\end{proof}
A relevant consequence of Proposition~\ref{prop:nonempty_minkowski_sum} is the following.
\begin{proposition}\label{prop:e_x_bar_x}
Let $e(k) =x(k)-\bar x(k)$, $\forall k \in \Z_{\geq 0}$. If $\bar x(k)\in \calX \ominus \calS$, then $e(k)\in \calS\Rightarrow x(k) \in \calX$.
\end{proposition}
\begin{proof}
    The result follows directly from the proof of Proposition~\ref{prop:nonempty_minkowski_sum}.
\end{proof}
Provided that the input to the nominal system is bounded, i.e., $\forall \bar{u}(k)\in\widetilde{\calU}:=[u_1, u_2]\subseteq \mathcal{U}$, $\forall k \in \Z_{\geq 0}$, the next theorem provides a sufficient condition for the existence of a linear state feedback controller ensuring that, $ \forall x(k) \in \calX$, the origin of the error dynamics~\eqref{eq:error-dynamics-scalar} is an asymptotically stable equilibrium, with a finite domain of attraction, whose estimate is denoted by $\calS$.
\begin{theorem} \label{thm:positive_invariance}
Let $\phi(k)=0$, $\forall k \in \Z_{\geq 0}$ and $\calS = [-s, s]$ be an interval satisfying condition~\eqref{eq:s_condition}. If
\begin{enumerate}
    \item $e(0)\in \calS$;
    \item $\bar{u}(k)\in \widetilde{\calU}=[u_1,u_2]$, $\forall k \in \Z_{\geq 0}$;
    \item $\bar x(k)\in \calX\ominus \calS$ $\forall k \in \Z_{\geq 0}$;
\end{enumerate}
and $K$ in \eqref{eq:feedback-policy} is such that, for some $0<q<1$,
    \begin{equation}
    \label{eq:k_condition}
         -1+q-(\bar a+\bar n\bar u(k))<K(\bar b +x(k)\bar n)<1-q-(\bar a +\bar n\bar u(k)),
    \end{equation}
$\forall x\in \mathcal{X}$, $\bar u \in \widetilde{\mathcal{U}}$, then the origin for the error dynamics \eqref{eq:error-dynamics-scalar} is an asymptotically stable equilibrium. Moreover, $\calS$ is an estimate of the DA of the origin for the system~\eqref{eq:error-dynamics-scalar}.
\end{theorem}  

\begin{proof} 
To prove the theorem, we must show that under the considered assumptions, the following candidate Lyapunov function
\begin{align}\label{eq:V_def}
    V(e(k)) = e(k)^2
\end{align}
is such that $\forall k \in \Z_{\geq 0}$
\begin{align}\label{eq:delta_v_ineq}
    \Delta V = e(k)^2 (\bar{L}_K(x(k),\bar u(k) )^2-1)<-qe(k)^2, 
\end{align}
and that $\mathcal{S}$ is forward invariant. As $V(e(k))$ is symmetric with respect to the origin, then $\lbrace -s, s\rbrace$ is a level set for \eqref{eq:V_def}. Therefore, the forward invariance of $\mathcal{S}$ would follow from \eqref{eq:delta_v_ineq} holding $\forall k$. To prove this, assume that $e(k)\in \mathcal{S}$. Since $\bar x(k)\in \mathcal{X}\ominus\mathcal{S}$ by assumption, Proposition~\ref{prop:e_x_bar_x} implies that $x(k)\in \mathcal{X}$. Moreover, since $\bar u(k) \in \widetilde{\calU}$ by hypothesis, if $K$ is selected according to \eqref{eq:k_condition}, then $-1+q < \bar{L}_K(x(k),\bar u(k) )< 1-q$. Hence, \eqref{eq:delta_v_ineq} holds at time $k$, implying that $\calS$ is forward invariant at time $k$ and thus $e(k+1)\in\mathcal{S}$. Overall, under the stated assumptions, we have proved that if $e(k)\in \mathcal{S}$, then \eqref{eq:delta_v_ineq} holds at time $k$ and $e(k+1)\in \mathcal{S}$. Since $e(0)\in \mathcal{S}$ by assumption, \eqref{eq:delta_v_ineq} holds $\forall k \in \Z_{\geq 0}$.

\end{proof} 
According to Theorem~\ref{thm:positive_invariance}, there exists a positively invariant set $\calS$ and a local feedback controller that stabilizes the error dynamics. The following proposition, adapted from the result in \cite{rakovic2003approximation} originally developed for linear systems, addresses the practical offline computation of the robust positively invariant (RPI) set $\calS_\phi$ for bilinear systems. 
\begin{proposition}\label{prop:S_phi_calc}
    Consider the controlled error dynamics \eqref{eq:error-dynamics-scalar}. If there exist a $\kappa \in \N $ and a $\theta\in [0,1)$ such that $\bar{L}_{\mathrm{max}}^\kappa\zon_\phi \subseteq \theta \zon_\phi$, with $\bar{L}_{\mathrm{max}} = \max_{x\in \calX,\,\bar{u}\in \widetilde\calU} |\bar{L}_K(x(k),\bar u(k))|$,  then 
\begin{equation*}
    \mathcal{S}_\phi(\theta,\kappa) = (1-\theta)^{-1} \bigoplus^{\kappa-1}_{i=0}\bar{L}_{\mathrm{max}}^i\zon_\phi
\end{equation*}
is a convex, compact, robustly positive invariant set of \eqref{eq:error-dynamics-scalar}. 
\end{proposition}
\vspace{0.5cm}

Note that the bilinear system can be represented as a linear time-varying system with system matrix $\bar L_K(x(k),\bar u(k))$ and can be upper-bounded by a linear time-invariant system using $\bar{L}_{\mathrm{max}}$. Since Theorem \ref{thm:positive_invariance} implies $0<\bar{L}_{\mathrm{max}}<1-q$, the results of \cite{rakovic2003approximation} can be applied directly.

\subsection{Control Phase}\label{subsec:Control}
In this section, we introduce a robust tube-based data-driven predictive control approach using the system representation obtained in the learning phase (Section~\ref{subsec:Learning}). The proposed controller is designed based on the nominal model~\eqref{eq:nominalsys} and employs a robust feedback controller to keep the noisy bilinear system~\eqref{eq:bil_sys} within a tube centered around the nominal trajectory~\eqref{eq:nominalsys}. Tightened constraint sets are designed for the noise-free nominal dynamics~\eqref{eq:nominalsys}, to ensure that the state and input constraints~\eqref{eq:constraints} are satisfied. Based on these considerations, we formulate the following data-driven optimal control problem at each time step~$t$:
\begin{subequations}\label{eq:MPC_scalar_final}
\begin{align}\nonumber
\underset{\bar u_t, \bar{x}(t|t)}{\min}\quad & 
\sum_{k=t}^{t+N-1} 
\Big( \|\bar{x}(k|t)-x_s\|_Q^2 
    {+} \|\bar{u}(k|t)-u_s\|_R^2 \Big)\\ 
& \qquad \qquad \qquad + \|\bar{x}(t+N|t)-x_s\|_P^2 
\label{eq:cost-function}\\
\text{s.t.}\quad
& \bar{x}(k+1|t) = \bar{a}\,\bar{x}(k|t) + \bar{b}\,\bar{u}(k|t)
+ \bar{n}\,\bar{x}(k|t)\,\bar{u}(k|t),
\label{eq:nominalconst}\\
& \bar{u}(k|t) \in \widetilde{\mathcal{U}}\cap \big(\mathcal{U} \ominus K\mathcal{S}_{\phi}),
\label{eq:ubar-constr}\\
& \bar{x}(k|t) \in \mathcal{X} \ominus \mathcal{S}_{\phi},
\label{eq:xbar-constr}\\
& x(t) \in \bar{x}(t|t) \oplus \mathcal{S}_{\phi},
\label{eq:x-constr}\\
& \bar{x}(t+N|t) \in \mathcal{X}_N \subseteq \mathcal{X} \ominus \mathcal{S}_{\phi}.
\label{eq:terminal-constr}
\end{align}
\end{subequations}
Here, at time step $t$, the sequences of nominal input and state decision variables are defined as $\bar{u}_t = \{\bar{u}(t|t), \dots, \bar{u}(t+N-1|t)\}$ and $\bar{x}_t = \{\bar{x}(t|t), \dots, \bar{x}(t+N|t)\}$, respectively, over a finite prediction horizon of length $N$. Let $[x_s^\top \; u_s^\top]^\top$ denote the desired steady-state operating point of the system~\eqref{eq:bil_sys}. The objective function~\eqref{eq:cost-function} includes positive weighting scalars $Q>0$, $R>0$, and $P>0$. Equation~\eqref{eq:nominalconst} describes the nominal dynamics of the system, while~\eqref{eq:ubar-constr} and~\eqref{eq:xbar-constr} impose the tightened input and state constraints, respectively. The relation between the measured state $x(t)$ and the corresponding nominal prediction $\bar{x}(t|t)$ is specified in~\eqref{eq:x-constr}. Finally, the terminal condition~\eqref{eq:terminal-constr} ensures that the predicted terminal state lies within the set $\calX_N = [\underline{x}_N, \bar x_N]$ which contains the desired steady-state operating point.

\begin{remark}
    Note that since $Ke(k)\in K \calS_\phi$, it follows from~\eqref{eq:feedback-policy} that the input constraint $u(k) \in \calU$ is satisfied by requiring $\bar u(k) \in \calU \ominus K \calS_\phi$. Moreover, Theorem~\ref{thm:positive_invariance} requires $\bar u(k) \in \widetilde{\calU}$. Hence, $\bar u(k)$ must satisfy $\bar u(k) \in \widetilde{\mathcal{U}}\cap \big(\mathcal{U} \ominus K\mathcal{S}_{\phi}\big)$.
\end{remark}

In the following, we provide conditions that guarantee the recursive feasibility of problem~\eqref{eq:MPC_scalar_final}.

\begin{theorem} \label{thm:theorem_3}
Assume that the problem~\eqref{eq:MPC_scalar_final} is feasible at time $t=0$ and there exists a gain $\bar K$ such that
\begin{subequations}\label{eq:assum_th_2}
\begin{align}
&u_r+\bar K(\bar x-x_r)\in \widetilde{\mathcal{U}}\cap \big(\mathcal{U} \ominus K\mathcal{S}_{\phi}\big) \label{eq:Kbar_feas},\\\label{eq:Kbar_condition}
&    -1<\bar a + \bar b \bar K + \bar nu_r + \bar n \bar x \bar K<1 ,
\end{align}
\end{subequations}
where $(x_r, u_r)$ is the equilibrium point of nominal system~\eqref{eq:nominalsys}, such that
\begin{equation}\label{eq:x_ru_r_def}
\begin{aligned}
x_r &= \frac{\bar{x}_N + \underline{x}_N}{2} \neq -\frac{\bar{b}}{\bar{n}}, \;
u_r = \frac{(1-\bar{a})x_r}{\bar{b} + \bar{n}x_r}, \\
&\; \forall \bar x\in \mathcal{X}_N\subseteq \mathcal{X}\ominus\mathcal{S}_{\phi}.
\end{aligned}
\end{equation}
then problem~\eqref{eq:MPC_scalar_final} is recursively feasible for all $t\in \Z_{\geq 0}$ \footnote{Note that $x_r=-\bar b/\bar n$ cannot represent an equilibrium of~\eqref{eq:nominalsys}, since the corresponding steady-state input would become unbounded.}. 
\end{theorem}

\begin{proof}
Assume that problem~\eqref{eq:MPC_scalar_final} is feasible at time $t$, and denote its optimal solution by $\bar u_t^*$ and $\bar x_t^*$.
At the subsequent time instant $t+1$, we construct a feasible candidate solution $(\bar x'_{t+1},\bar u'_{t+1})$
of~\eqref{eq:MPC_scalar_final} by defining the candidate input sequence as $\bar u'_{t+1} = \{\bar{u}^*(t+1|t), \dots, \bar{u}^*(t+N-1|t), \bar{u}'(t+N|t+1)\}$.
and subsequently $\bar x'_{t+1} = \{\bar{x}^*(t+1|t), \dots, \bar{x}^*(t+N|t), \bar{x}'(t+N+1|t+1)\}$.
From \eqref{eq:Kbar_feas}, it follows that it is feasible to select $\bar u'(t+N|t+1) = u_r+\bar K(\bar x^*(t+N|t)-x_r) $ which implies that
$\bar x'(t+N+1|t+1)-x_r =
(\bar a + \bar b \bar K + \bar n u_r + \bar n\bar x^*(t+N|t)\bar K)( \bar{x}^*(t+N|t)-x_r)$.
In turn, following the same argument as in Theorem \ref{thm:positive_invariance}, it is possible to show that if $\bar K$ fulfills \eqref{eq:Kbar_condition}, then $\bar x'(t+N+1|t+1)\in \mathcal{X}_N$. Finally, as \eqref{eq:MPC_scalar_final} is assumed to be feasible at time $t=0$, then the thesis follows by induction.
\end{proof}

\begin{remark}
In Theorem~\ref{thm:theorem_3}, a feasible solution of the predictive control problem~\eqref{eq:MPC_scalar_final} is obtained by (i) applying a feedforward input that sets the equilibrium of the nominal system~\eqref{eq:nominalsys} at the midpoint $x_r$ of $\calX_{\mathcal{N}}$, and (ii) applying a feedback control law that stabilizes the nominal system around $x_r$. Therefore, whenever recursive feasibility is at risk, the goal of steering the system to the desired setpoint $x_s$ is temporarily relaxed in favor of stabilizing the system at the auxiliary equilibrium point $x_r$.
\end{remark}

\begin{corollary}
        If there exist gains $K$ and $\bar{K}$, and a set $\widetilde{\mathcal{U}}$, such that the conditions of Theorem~\ref{thm:positive_invariance} and Theorem~\ref{thm:theorem_3} are simultaneously satisfied with $\mathcal{S}=\mathcal{S}_\phi$, then the control law $u(k) = \bar{u}(k)+K(x(k)-\bar{x}(k))$ ensures that the resulting closed-loop trajectory satisfies all constraints, i.e., $x(t) \in \calX$ and $u(t) \in \calU, \forall t \in \mathbb{Z}_{\geq 0}$.
\end{corollary}

\section{Numerical Examples}\label{sec:numerical-simulations}
\begin{figure*}
    \centering
    \subfloat[\label{fig:Tin}]{%
        \includegraphics[width=0.46\textwidth]{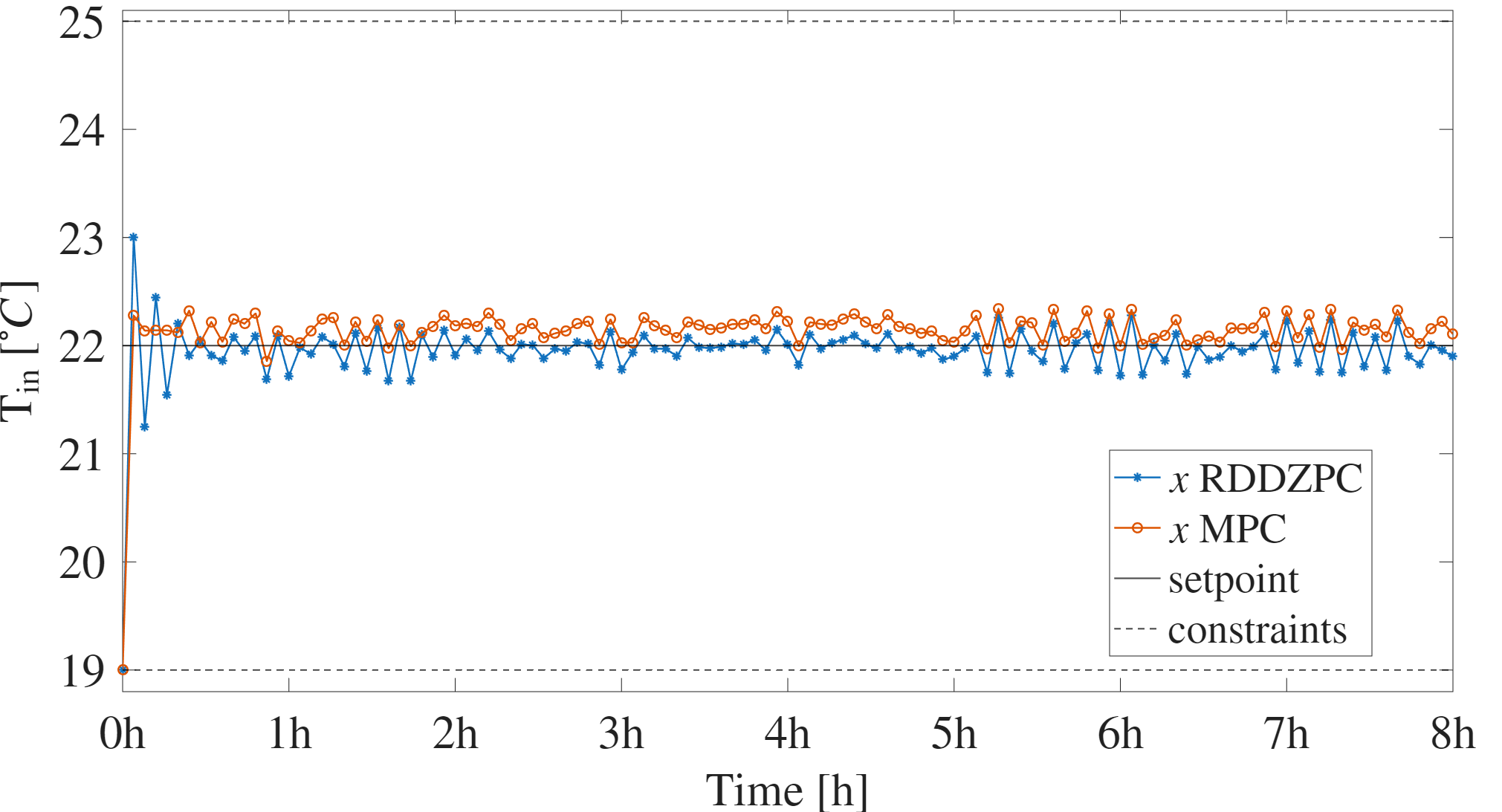}%
    }\hfill
    \subfloat[\label{fig:mdot}]{%
        \includegraphics[width=0.46\textwidth]{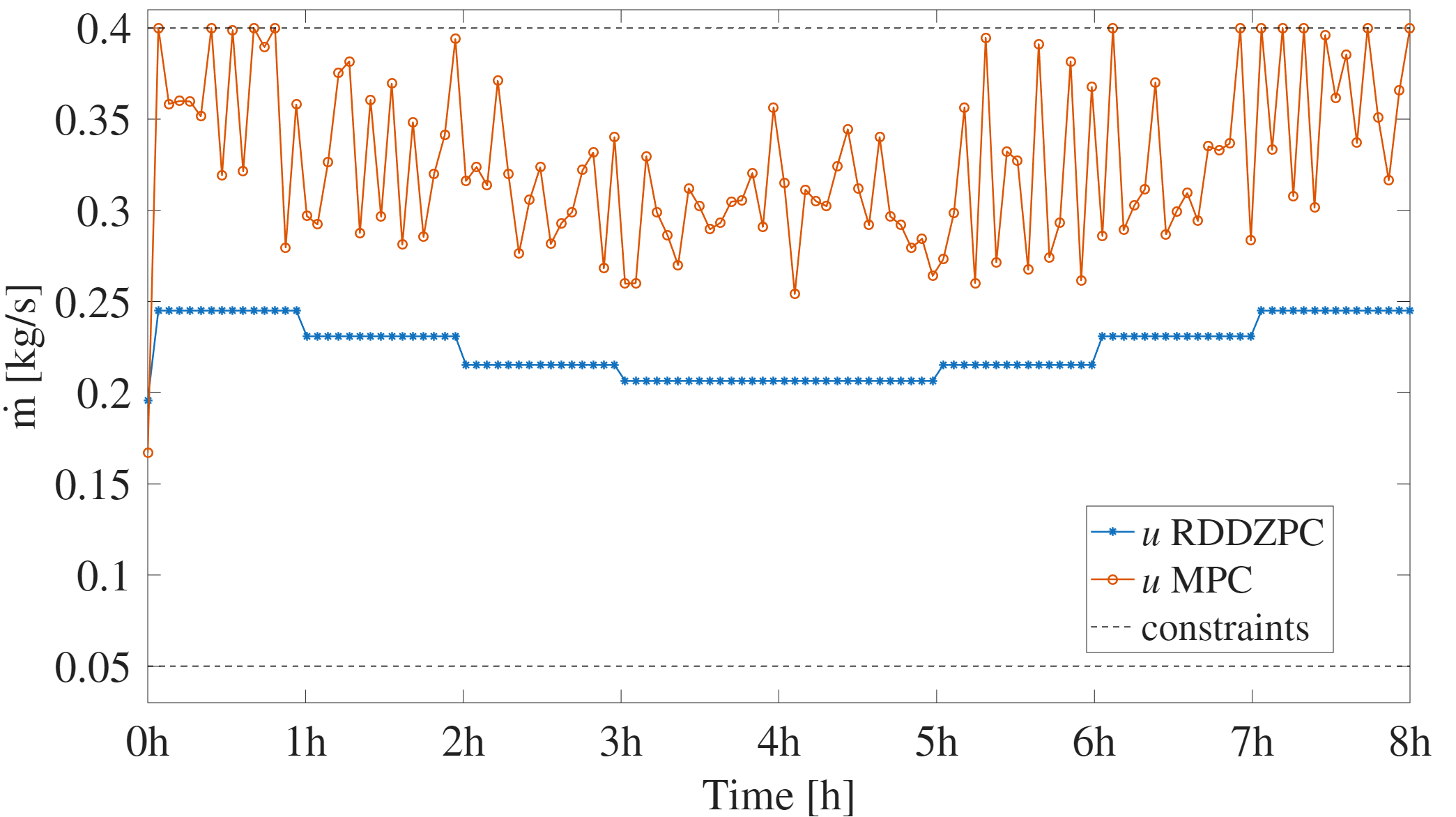}%
    }
    \caption{Closed-loop indoor temperature trajectories and optimal control inputs obtained using the proposed RDDZPC and conventional MPC schemes: (a) indoor temperature trajectories; (b) optimal control inputs. The sampling time is 4 min.}
    \label{fig:simulation_results}
\end{figure*}
In this section, we evaluate the performance of our proposed algorithm using a simplified model of a building HVAC system (with parameters derived from a digital model of one of the KTH Live-In Lab testbeds, a lecture building testbed at KTH, see details in \cite{FARJADNIAElsevier,molinari2023using}). Specifically, we consider a thermal model of a single zone, in which heating is supplied through a balanced mechanical ventilation: 
\begin{align}
    x(k+1)-\hat T_{\mathrm
    {{out}}}(k) = 0.96(x(k)-\hat T_{\mathrm{{out}}}(k))\notag\\
    +157.70 u(k)-6.98x(k)u(k)+w(k)\label{eq:scalar_HVAC}
\end{align}
and obtained by forward Euler discretization of the respective continuous-time model with a sampling time of $240$s. Here, the state $x = \mathrm{T_{in}}$ represents the indoor temperature $[^{\circ}\mathrm{C}]$, the control input $u = \dot m$ denotes the mass flow rate $[\rm{kg}/\rm{s}]$, and $w$ accounts for the forecast error in the outside weather forecast $ \mathrm{\hat T_{out}}$. The data matrix $D$ is constructed using 10 trajectories of length 300 time steps. We assume $\zon_w = \langle 0, 0.17 \rangle$. The constraints of the control problem are $\calU = \langle 0.23, 0.18\rangle$, $\calX = \langle 22, 3\rangle$. The robust positive invariant set is $\calS_{\phi} = \langle 0, 2.39\rangle$. Note that the additional exogenous signal $\hat T_{\rm out}(k)$ in \eqref{eq:scalar_HVAC} does not affect the error dynamics, and consequently, does not influence the computation of $K$, as it appears in both the actual and nominal system dynamics. During the control phase, the objective is to regulate the indoor temperature to the desired setpoint $x_s = 22^{\circ}\mathrm{C}$ under a time-varying outdoor temperature forecast $\hat{T}_{\rm{out}}(k) = -4+5\mathrm{sin}\left(\frac{\pi}{7}\left\lfloor \frac{k-1}{15} \right\rfloor\right), \ \ k=0,\dots,120$ which mimics a realistic scenario in which, over $8$ hours, the temperature rises from $-4^{\circ}\mathrm{C}$ to approximately $1^{\circ}\mathrm{C}$ and subsequently decreases to $-4^{\circ}\mathrm{C}$. Tightened constraints for the nominal state and nominal control input are computed as $\calX\ominus\calS_{\phi}= \langle 22,0.61 \rangle$, $\widetilde{\mathcal{U}}\cap \big(\mathcal{U} \ominus K\mathcal{S}_{\phi})= \langle 0.17, 0.07\rangle$, and the terminal constraint is $\calX_N= \langle 22, 0.6\rangle$. Note that to ensure recursive feasibility in the presence of the additional exogenous signal $\hat T_{\rm out}(k)$ in \eqref{eq:scalar_HVAC}, it is necessary to verify that condition~\eqref{eq:assum_th_2} of Theorem~\ref{thm:theorem_3} holds  for all values of $u_r$ that make $x_r=x_s =22^{\circ}\mathrm {C}$ an equilibrium of the nominal dynamics. The cost function in~\eqref{eq:MPC_scalar_final} is defined by setting $Q=1$, $R=0.5$, and $P=5$, while the prediction horizon is set to $N = 4$. For comparison, we implemented both our robust data-driven zonotopic predictive control (RDDZPC) methodd and a conventional model predictive control (MPC) approach based on an identified model obtained from the available data. The resulting indoor temperature and control input trajectories are shown in Figs.~\ref{fig:Tin} and \ref{fig:mdot}, respectively. It can be observed that the conventional MPC yields a nonzero average tracking error, i.e., the mean value of $x(k)-x_s$ differs from zero. This bias results in a substantially higher control effort than that required by RDDZPC. In particular, the cumulative control effort, defined as $\sum_{k=0}^{119} u(k)^2$, is 6.05 for RDDZPC, whereas it is 12.88 for MPC. It should be noted that this case study considers a simplified scenario, favorable for conventional MPC.

\section{Conclusions}\label{sec:conclusion}
This paper proposes a robust data-driven zonotopic predictive control approach for unknown bilinear systems subject to bounded process noise. The predictive control algorithm uses a data-driven representation of the unknown bilinear system, derived in an offline learning phase, from noisy input-state data. The RPI set, computed for the error dynamics to account for both model mismatch and process noise, along with the corresponding state feedback controller, is employed in the optimal control design formulated based on nominal dynamics. This design ensures robust constraint satisfaction and guarantees recursive feasibility of the optimization problem.
To overcome the challenges associated with handling bilinear dynamics without resorting to linearization, the theoretical results are derived for \textit{scalar} unknown bilinear systems, a case that nonetheless aligns with the smart building application motivating this work.
Future work will focus on the general higher-dimensional case and on unknown networked systems, exemplified by the control of multi-zone buildings.

\bibliographystyle{IEEEtran}
\bibliography{IEEEabrv,biblio}
\end{document}